\documentclass[%
 reprint,
 superscriptaddress,
 amsmath,amssymb,
 aps,
 prc,
floatfix,
]{revtex4-2}

\usepackage{graphicx}
\usepackage{dcolumn}
\usepackage{bm}
\usepackage{xcolor}
\usepackage[normalem]{ulem}
\usepackage[dvipsnames]{xcolor}
\usepackage{mathtools}
\usepackage{amsmath}
\usepackage{mathrsfs}
\usepackage{gensymb}
\usepackage{hyperref}
\usepackage{cleveref}[2012/02/15]
\crefformat{footnote}{#2\footnotemark[#1]#3}
\usepackage{lineno}
\usepackage{changes}
\definechangesauthor[color=blue]{JCZ}
\definechangesauthor[color=violet]{NP}

\begin{document}

\preprint{APS/123-QED}

\title{Estimation of charged-current neutrino cross sections on $^{208}$Pb}

\author{N.D. Pathirana}
\thanks{These authors contributed equally to this work.}
\affiliation{Facility for Rare Isotope Beams, Michigan State University, East Lansing, MI 48824, USA\looseness=-1}
\affiliation{Department of Physics and Astronomy, Michigan State University, East Lansing, MI 48824, USA\looseness=-1}

\author{R. Smolovi\'{c}}
\thanks{These authors contributed equally to this work.}
\affiliation{Department of Physics, Faculty of Science, University of Zagreb, Bijeni\v{c}ka cesta 32, 10000 Zagreb, Croatia\looseness=-1}

\author{E. Litvinova}
\affiliation{Department of Physics, Western Michigan University, Kalamazoo, MI 49008, USA\looseness=-1}

\author{N. Paar}
\affiliation{Department of Physics, Faculty of Science, University of Zagreb, Bijeni\v{c}ka cesta 32, 10000 Zagreb, Croatia\looseness=-1}

\author{A. Ravli\'{c}}
\affiliation{Facility for Rare Isotope Beams, Michigan State University, East Lansing, MI 48824, USA\looseness=-1}
\affiliation{Department of Physics, Faculty of Science, University of Zagreb, Bijeni\v{c}ka cesta 32, 10000 Zagreb, Croatia\looseness=-1}

\author{R.G.T. Zegers}
\email{zegers@frib.msu.edu}
\affiliation{Facility for Rare Isotope Beams, Michigan State University, East Lansing, MI 48824, USA\looseness=-1}
\affiliation{Department of Physics and Astronomy, Michigan State University, East Lansing, MI 48824, USA\looseness=-1}

\date{\today}

\begin{abstract}
The $^{208}$Pb($\nu_{e}$,$e^{-}$) reaction is studied for neutrino energies ranging from 0 to 80 MeV by comparing and combining experimental results for the Gamow-Teller and Fermi strength distributions from charge-exchange experiments with theoretical calculations in the proton-neutron Relativistic Random Phase and Relativistic Time Blocking Approximations. The theoretical calculations are necessary for estimating contributions to the neutrino-nucleus cross sections from transitions with other multipolarities that become dominant at higher neutrino energies. The neutrino-nucleus cross sections in the complete calculation are compared with calculations in the zero-momentum transfer approximation. The zero-momentum transfer approximation leads to a large overestimate of the cross section for neutrino energies above 30 MeV. On the other hand, the inclusion of contributions from transitions other than Gamow-Teller and Fermi in the full calculation increases the cross section by about the same amount as the reduction caused by finite-momentum-transfer effects. As a consequence, a reported discrepancy between the measured  charged-current neutrino-$^{208}$Pb cross section by the COHERENT collaboration and an estimate based on the zero-momentum transfer approximation remains unresolved, in spite of the much improved estimate for the cross sections obtained in this work.   

\end{abstract}

\maketitle

\maketitle

\section{\label{sec:level1}Introduction}
Neutrino--nucleus reactions are of fundamental importance in nuclear, particle, and astrophysics~\cite{Kolbe2003,Langanke2003}. Detecting and studying such interactions, whether from accelerator-based or astrophysical sources, provides insights into properties of neutrinos and stellar phenomena. For example, neutrinos emitted during type-II supernova explosions offer a unique probe of the stellar core, as they can escape from regions where other particles cannot~\cite{Bethe1990}. Measurements of their energy, time, and flavor distributions therefore yield valuable information about the explosion mechanism, the fate of the star, and intrinsic neutrino properties such as mass and oscillation behavior~\cite{Duan2010,Mirizzi2016}. Therefore, achieving precise neutrino spectroscopy is crucial for current neutrino experiments as well as for the development of future advanced detection systems~\cite{Kolbe2001,Volpe2002,Jachowicz2002}.

Since neutrinos interact only weakly with matter, their detection by Earth-based detectors relies on elastic and inelastic neutrino–nucleus scattering processes. In the elastic process, the recently observed coherent elastic neutrino–nucleus scattering (CE$\nu$NS) \cite{Akimov2017} occurs when a neutrino scatters off a target nucleus via exchange of a neutral $Z^{0}$ boson, leaving the nucleus in its ground state. This process probes the weak neutral current and provides a sensitive test of the neutron density distribution and weak nuclear form factor of the target nucleus, while also offering a possible window to new physics beyond the Standard Model \cite{Akimov2017,Akimov2021,VanDessel2023}. Inelastic neutrino–nucleus interactions occur through charged-current (CC) or neutral-current (NC) exchange. These reactions play an important role in supernova neutrino detection and modeling, as they excite and transmute nuclei, producing electrons and particles that decay from the excited nuclei, which carry direct information about the neutrino flavor, energy spectrum, and oscillation dynamics \cite{Kolbe2002,Kolbe2001,Volpe2002,Jachowicz2002}. In this work, we focus on the inelastic process, in particular on CC neutrino–nucleus interactions, for neutrino energies below 80 MeV.

In the inelastic process, NC interactions allow all neutrino and antineutrino flavors ($\nu_e$, $\bar{\nu}_{e}$, $\nu_{\mu}$, $\bar{\nu}_{\mu}$, $\nu_{\tau}$, $\bar{\nu}_\tau$) to scatter off a target nucleus via exchange of a $Z^{0}$ boson, leaving the target nucleus in an excited state without changing its charge. However, in CC reactions, only electron-neutrino ($\nu_e$) interactions play a dominant role in the average supernova energy range, as their cross sections are an order of magnitude larger than those of other inelastic interaction types. This dominance arises because supernova neutrinos do not have sufficient energy to produce heavier 
$\mu$ and $\tau$ leptons. In addition, $\bar{\nu}_e$--CC reactions are suppressed by Pauli blocking in neutron-rich environments \cite{Kolbe2001,Volpe2002,Jachowicz2002}. 

In the $\nu_e$--CC process, an incoming $\nu_e$ is absorbed by a neutron in the target nucleus via exchange of a $W^{+}$ boson, producing an outgoing electron and a daughter nucleus with one additional proton. This process is governed by isovector transitions from the ground state of the target nucleus to the daughter nucleus, through different angular momentum transfers of $\Delta L = 0, 1, 2, \dots$. For average supernova neutrino energies below 30 MeV, the $\nu_e$--CC interactions are dominated by the allowed isobaric-analog state (IAS) and Gamow-Teller (GT) transitions, while contributions from forbidden transitions become significant only at neutrino energies above 30 MeV \cite{Volpe2002,Paar2008,Civitarese2016,Almosly2016}. 



$^{208}$Pb has been proposed as a detection medium for supernova neutrinos and is also used as a shielding material in neutrino experiments~\cite{Fuller1999,Kolbe2001,Engel2003,Bandyopadhyay2017}. Beyond detection applications, $^{208}$Pb is also sensitive to possible neutrino oscillation effects, as the emission of one or two neutrons from the excited $^{208}\mathrm{Bi}$ nucleus depends on the energy spectrum of the incoming $\nu_e$, making it a potential probe for flavor conversion phenomena~\cite{Volpe2002,Engel2003,Kolbe2001}. It is, therefore, important to obtain accurate cross-section data for the CC $\nu_e$--$^{208}$Pb reaction. In this paper, a combination of experimental data and theoretical calculations is used to provide improved understanding and estimate for this cross section. 

On the experimental side, the $^{208}\mathrm{Pb}(^{3}\mathrm{He},t)$ charge-exchange (CE) reaction was used to extract GT strengths. These strengths were used to test theoretical models and to estimate the CC $\nu_e$--$^{208}$Pb cross section. CE reactions at intermediate energies of $\gtrsim 100$ MeV/u are a tool for the model-independent extraction of GT transition strengths, $B$(GT), including transitions with $Q$ values inaccessible through electron capture (EC) or $\beta$-decay studies \cite{TADDEUCCI1987,FUJITA2011549,Frekers2018,Langanke_2021}. The extraction of $B$(GT) is based on its proportionality to the CE cross section at zero-momentum transfer [$\left(\frac{d\sigma}{d\Omega}\right)_{q=0}$] ~\cite{TADDEUCCI1987,Zegers2007,FUJITA2011549,Wakasa2012}:
\begin{eqnarray}
\left(\frac{d\sigma}{d\Omega}\right)_{q=0} = \hat{\sigma}_{GT}B\mathrm{(GT)},
\label{eq:two}
\end{eqnarray}
where $\hat{\sigma}_{GT}$ is the unit cross section. A similar proportionality holds between the Fermi transition strength, $B$(F), and the CE cross section. However, since the Fermi transition is associated with the excitation of the IAS of the ground-state of the parent nucleus and its excitation exhausts the Fermi sum rule,  which is ($N-Z$) ~\cite{IKEDA1963271}, there is no significant uncertainty in its contribution to the neutrino cross sections due to nuclear structure effects.  


The $^{208}$Pb($^{3}$He,$t$) data used in this analysis are the same as those used for the results published previously in Ref.~\cite{Zegers2003}. In that reference, the focus was on the excitation and decay of the isovector giant monopole resonances. Differential cross sections presented in this work are unchanged from those of Ref. ~\cite{Zegers2003}, but the extraction of GT transition strengths through a multipole decomposition analysis (MDA - discussed below) is new and not pursued in the original publication. Other $\Delta T_{z}=-1$ charge-exchange reactions on $^{208}$Pb have been performed in the past. Besides Ref.~\cite{Zegers2003}, Krasznahorkay et al.~\cite{PhysRevC.64.067302} and Akimune et al. ~\cite{AKIMUNE1994107} studied the GT resonance in $^{208}$Bi by using the ($^{3}$He,$t$) reaction at $E(^{3}$He)=450 MeV. The latter experiment focused on the microscopic structure of the GT resonance through the study of the decay by proton emission following the excitation. GT transitions to low-lying excited states in $^{208}$Bi and the GT resonance were also identified by J{\"a}necke et al.~\cite{JANECKE19911} in the ($^{3}$He,$t$) reaction at $E(^{3}$He$)=200$ MeV. Flanders et al.~\cite{Flanders1989} studied the GT strength distribution by using the ($p$,$n$) reaction at $E_{p}=134.3$ MeV. While the above results are qualitatively consistent with the present analysis, this work will be compared and combined with the results from a more recent analysis of the $^{208}$Pb($\vec{p}$,$\vec{n}$) experiment at $E_{p}=296$ MeV by Wakasa et al.~\cite{Wakasa2012}, primarily because of the consistent approach of using an MDA to extract the $\Delta L=0$ strength from the excitation energy spectrum, which has become the preferred method of analyzing the multipole contributions. In the present analysis, an excitation-energy resolution of 200 keV full width at half maximum (FWHM) is achieved, significantly better than the 2 MeV obtained in the $^{208}$Pb($\vec{p}$,$\vec{n}$) experiment, which is advantageous for studying details of the GT strength distributions at low excitation energies. On the other hand, the determination of the unit cross section $\hat{\sigma}_{GT}$ has a smaller uncertainty for the $^{208}$Pb($\vec{p}$,$\vec{n}$) reaction than for the $^{208}$Pb($^{3}$He,$t$) reaction, which is advantageous for the determination of the absolute GT strengths.       

The experimental results for the $B$(GT) distribution are compared with two different theoretical frameworks, both with foundations in covariant density functional theory: the proton-neutron Relativistic Random Phase Approximation (pnRRPA) and the proton-neutron Relativistic Time Blocking approximation (pnRTBA), which are introduced in the next section. The first of these two approaches is then used to estimate contributions to the neutrino cross section from transitions other than GT and Fermi in nature. Finally, the experimental and theoretical results are combined to give the best estimate for the CC neutrino cross section as a function of neutrino energy.

\section{Theoretical framework}
\label{sec:theory}
\subsection{Proton-neutron Relativistic Random Phase Approximation (pnRRPA)}
The pnRRPA is built on a Dirac–Hartree description of the nuclear ground state \cite{Niksic2014}, with both the mean field and the residual particle–hole interaction derived consistently from the density-dependent point-coupling interaction~\cite{Vale2021}. Its coupling strengths explicitly include density dependence~\cite{Niksic2008}, which effectively accounts for medium effects. In this work we employ pnRRPA with the DD-PCX interaction~\cite{Yuksel2019}, constrained not only by nuclear ground-state data but also excitation properties, providing a well-constrained isovector channel necessary for reliable description of isospin-sensitive observables in neutron-rich nuclei. For unnatural-parity spin–isospin excitations, the residual interaction additionally includes an isovector–pseudovector contact term \cite{Paar2003}, enabling the description of Gamow–Teller and higher-multipole charge-exchange transitions \cite{Vale2021}.

\subsection{Proton-neutron Relativistic Time Blocking approximation (pnRTBA)}
The pnRTBA \cite{LitvinovaSchuck2019,MarketinLitvinovaVretenarEtAl2012,LitvinovaBrownFangEtAl2014} is an extension of pnRRPA accounting for the leading effects of particle-vibration coupling. It is increasingly used for describing nuclear excited states and strength distributions in both neutral and charge-exchange channels. Both approaches result from the general response theory, which can be formulated within the relativistic equation-of-motion (REOM) framework, providing a microscopic description of excited states through the two-fermion propagator in a correlated medium. In this framework, the response function satisfies the Bethe–Salpeter–Dyson equation (BSDE) whose interaction kernel naturally separates into a static and a dynamical part. Retaining only the static kernel gives rise to the relativistic random phase approximation (RRPA), while the energy-dependent dynamical kernel incorporates long-range correlations beyond RRPA, which, in the coupling regime of nuclear structure, are dominated by emergent coupling of particle-hole excitations to collective vibrations, the (quasi)particle-vibration coupling (qPVC). Truncating the hierarchy of equations of motion at the leading order of qPVC yields the $ph\otimes phonon$ approximation, where qPVC provides the major mechanism for the spreading and fragmentation of nuclear excitations. Unlike the phenomenological time blocking formulation, the REOM framework derives these approximations systematically from the underlying microscopic many-body theory and can be extended to higher configuration complexities of order $n$, characterizing the number of correlated quasiparticle pairs in the excited states, dubbed REOM$^n$ \cite{LitvinovaSchuck2019}. 

Compared to the pnRRPA, the inclusion of the dynamical qPVC kernel of the $ph\otimes phonon$ kind leads to the proton-neutron relativistic time blocking approximation (pnRTBA), representing the charge-exchange sector of the REOM$^2$. Analogously, in pnRTBA, proton-neutron particle-hole configurations are coupled to phonons, resulting in a microscopic description of the fragmentation of the charge-changing strength distributions beyond pnRRPA. The present realization of pnRTBA employs the NL3* parametrization for the Dirac-Hartree ground state \cite{NL3star} and the calculation scheme previously applied to pnRTBA calculations for the Gamow-Teller and spin-dipole responses of Refs.  
\cite{MarketinLitvinovaVretenarEtAl2012,LitvinovaBrownFangEtAl2014,RobinLitvinova2016,Robin2019,LitvinovaRobinWibowo2020} as well as the isovector giant monopole resonance \cite{Scott2017}.

\subsection{Neutrino cross section calculations}
To calculate the inclusive cross sections for low-energy charged-current neutrino-nucleus reactions, we employ the standard formalism of Ref. \cite{Walecka1975}, in which the nuclear response is contained within the reduced matrix elements of the Coulomb, longitudinal, transverse-electric, and transverse-magnetic multipole operators.
Two treatments are considered. First, for the calculation based on pnRRPA with the DD-PCX interaction, we perform the full finite-momentum-transfer calculation, retaining the contributions from multipole channels $J^\pi=0^\pm,...,4^\pm$, and thereby including both allowed and forbidden transitions, following the approach in Ref. \cite{Paar2008}. Second, we employ the allowed approximation, which reduces the full nuclear response to Fermi $(J^\pi=0^+)$ and Gamow-Teller $(J^\pi=1^+)$ transitions in the zero-momentum transfer limit, $q = 0$. Since the Fermi strength is concentrated in the isobaric analog state, the $B(\text{GT})$ distribution is the only remaining model-dependent nuclear structure input in this treatment. 
For both the full and allowed pnRRPA, we consider calculations with the quenched value of the weak axial coupling constant $g_A = 1.0$, following Ref. \cite{Paar2011}. This accounts for the quenching of Gamow-Teller strength associated, in part, with the correlations beyond the 1p-1h configuration space of the RPA \cite{Gambacurta2021, LitvinovaBrownFangEtAl2014}. Since there is some uncertainty in applying this quenched value for transitions other than Gamow-Teller, the impact of this choice will be tested by also performing a calculation in which the unquenched value, $g_A = 1.262$, is used for these other transitions.  
In all calculations, Coulomb distortion of the outgoing-electron wave function in the field of the daughter nucleus is treated using the Fermi-function correction at lower neutrino energies and the Effective Momentum Approximation at higher energies, following the prescription in Ref. \cite{Paar2008}.

\section{Experiment and Analysis}
The experimental data were obtained from an experiment performed in 2002 at the Research Center for Nuclear Physics (RCNP) and previously published in Ref. ~\cite{Zegers2003}. For completeness, we summarize key information about the experiment here. The Azimuthally Varying Field (AVF) and Ring cyclotrons were coupled to accelerate a beam of $^{3}$He to 410 MeV and transported to the $^{208}$Pb target with a thickness of 10.1 mg/cm$^{2}$ through the WS beam line, connecting the separated-sector Ring cyclotron and the Grand Raiden Spectrometer (GRS) \cite{FUJIWARA1999,WAKASA2002,Zegers2003}. The scattered tritons were detected and their momenta analyzed in the focal plane of the GRS. The GRS was set at -5.2 mrad with respect to the beam axis, and three different magnetic fields were used to cover an excitation-energy range from 0 to 65 MeV. The excitation energy of $^{208}$Bi was determined using a missing mass calculation, achieving an energy resolution of 200 keV (FWHM). To determine the vertical component of the scattering angle, the ‘off-focus’ mode was employed \cite{FUJITA2001}. Using a sieve slit, angle calibrations were performed at each setting. Angular resolutions of 0.2$^\circ$ and 0.4$^\circ$ (FWHM) were obtained for the horizontal ($\theta_{h}$) and vertical ($\theta_{v}$) components of the scattering angle, respectively \cite{Zegers2003}.

\begin{figure}[htb]
\centering
\includegraphics[width=\columnwidth,clip]{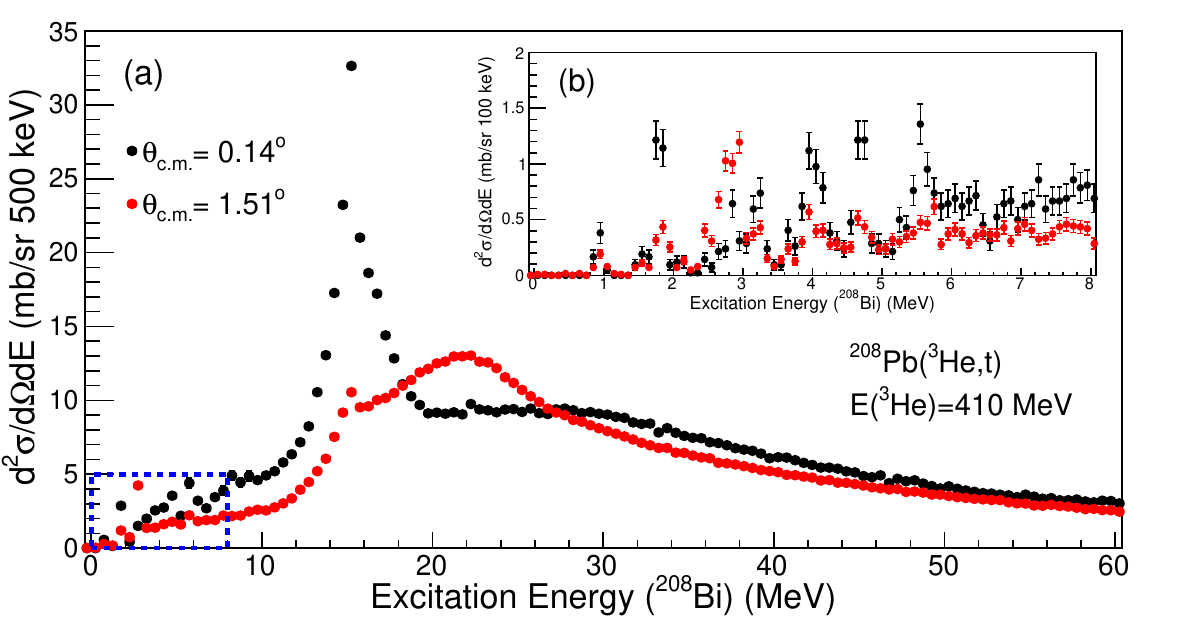}\\[-0.4ex]
\includegraphics[width=\columnwidth,clip]{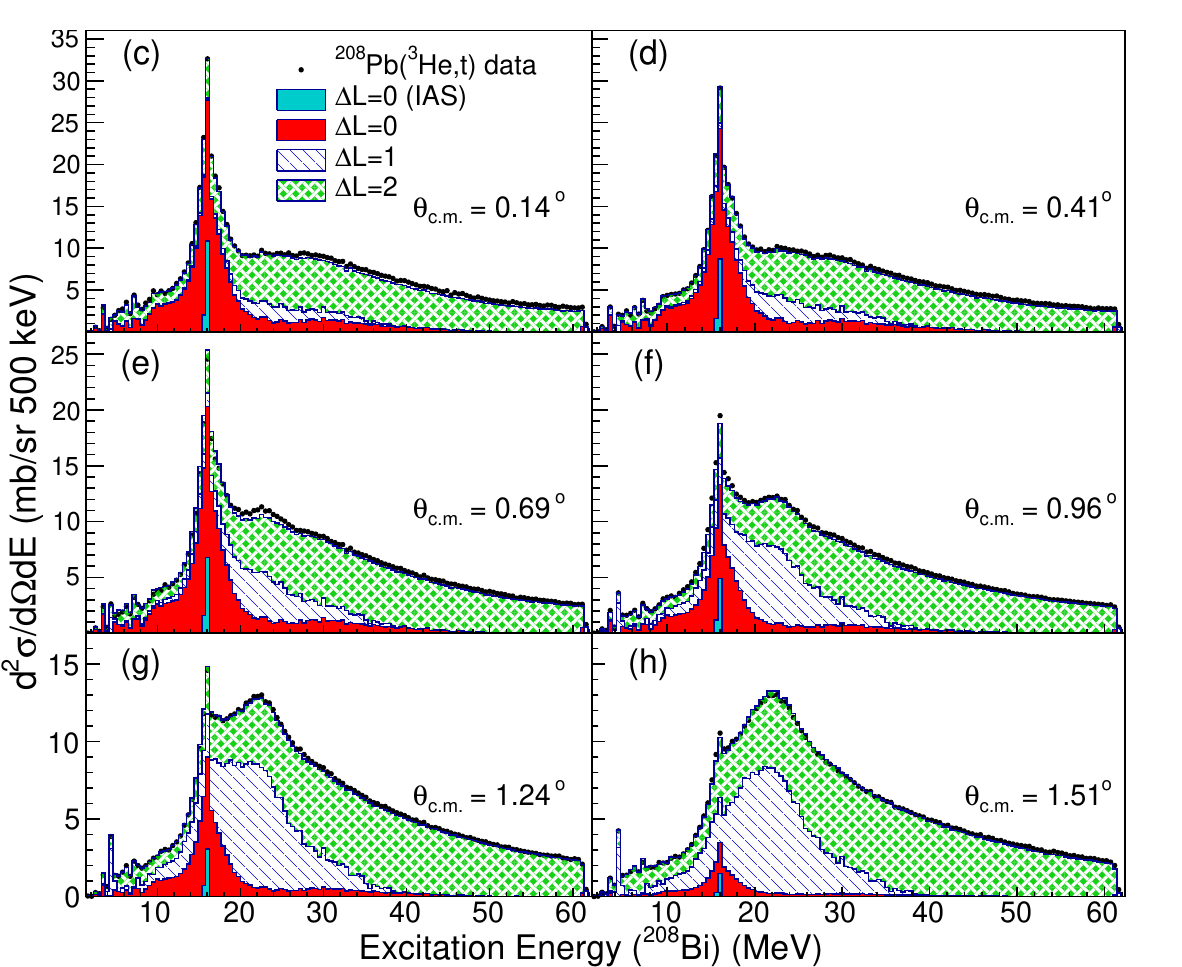}
\caption{%
(a) Double-differential cross sections at $\theta_{\mathrm{c.m.}} = 0.14^{\circ}$ (black dots) and $\theta_{\mathrm{c.m.}} = 1.51^{\circ}$ (red dots) from the $^{208}$Pb($^{3}$He,t) experiment are shown over the 0-60 MeV excitation-energy range with 500 keV binning. Error bars represent statistical uncertainties. (b) The inset shows the same spectra but in the 0–8 MeV region with finer 100 keV binning, emphasizing the low-lying excitations. (c)–(h) The same double-differential cross sections over the full excitation-energy range with 500 keV binning are shown for additional scattering angles, together with colored histograms representing contributions from excitations with different angular momenta $\Delta L$, obtained from the multipole decomposition analysis (MDA).}
\label{fig:double_differential}
\end{figure}

The double-differential cross sections of the $^{208}$Pb($^{3}$He,$t$) reaction were determined up to an excitation energy of 60 MeV for center-of-mass scattering angles of $\theta_{\mathrm{c.m.}} \lesssim 1.79^{\circ}$. The resulting spectra at the most forward angle, $\theta_{\mathrm{c.m.}} = 0.14^{\circ}$, and at a small finite angle, $\theta_{\mathrm{c.m.}} = 1.51^{\circ}$, are shown in Fig.~\ref{fig:double_differential}(a) over the 0–60 MeV excitation-energy range with an energy binning of 0.5 MeV. The inset, Fig.~\ref{fig:double_differential}(b), displays the same spectra but for the 0–8 MeV region with a finer binning of 0.1 MeV, highlighting transitions to low-lying excited states. Monopole transitions associated with no transfer of angular momentum ($\Delta L=0$), including GT and Fermi transitions, peak at $0^{\circ}$. Dipole transitions ($\Delta L=1$) peak at about $1.5^{\circ}$. Transitions with $\Delta L>1$ have relatively flat distributions at forward scattering angles. Based on Fig.~\ref{fig:double_differential}(a), strong monopole contributions associated with GT transitions are observed below $\sim 18$ MeV, including the excitation of the IAS at $E_{x}(^{208}$Bi$)=15.17$ MeV. Several GT transitions to isolated states below $E_{x}(^{208}$Bi$)=8$ MeV are observed in Fig.~\ref{fig:double_differential}(b).  
The peak at 22 MeV in the spectrum at $1.51^{\circ}$ is due to the excitation of the isovector spin-transfer and non-spin transfer dipole resonances.  

\begin{figure}[htb]
\includegraphics[width=0.5\textwidth,clip]{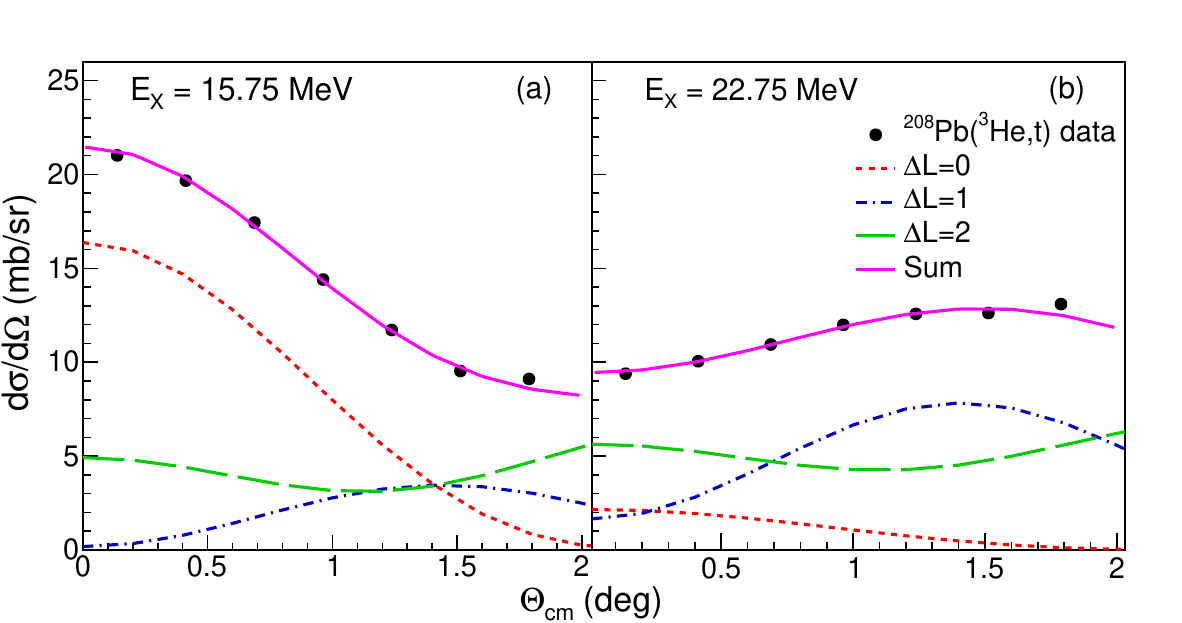}
\caption{The angular distributions for the $^{208}$Pb($^{3}$He,t) reaction at (a) $E_{x} = 15.75$ MeV and (b) $E_{x} = 22.75$ MeV are shown by the black data points. The results from the MDA, based on DWBA calculations for angular-momentum transfers of $\Delta L = 0, 1, 2$, are represented by the colored lines, and their sum is shown by the pink solid line.} 
\label{fig:MDA}
\end{figure}

Double-differential cross sections for six scattering-angle ranges are shown in Figs.~\ref{fig:double_differential}(c)–(h). These double-differential cross sections contain contributions from excitations corresponding to different orbital angular momentum transfers ($\Delta L = 0,1,2,\dots$). To isolate the $\Delta L = 0$ component, which is necessary for extracting the Gamow-Teller (GT) strength, an MDA was performed \cite{BONIN1984,MOINESTER198941,PhysRevC.55.2909}. In the MDA, the experimentally measured differential cross sections for each excitation-energy bin were fitted using a linear combination of theoretically calculated differential cross sections associated with the transfer of different units of angular momentum ($\Delta L$):
\begin{eqnarray}
\left(\frac{d\sigma}{d\Omega}\right)_{\rm exp} = \sum_{i} a_{i}\left(\frac{d\sigma}{d\Omega}\right)_{\mathrm{theo}}^{\Delta L_{i}},
\label{eq:one}
\end{eqnarray}
where $a_{i}$ and $\left(\frac{d\sigma}{d\Omega}\right)_{\mathrm{theo}}^{\Delta L_{i}}$ represent the fitting parameters and the theoretical cross sections for each multipole contribution, with $i = 0,1,2$. Only contributions up to $\Delta L = 2$ were considered in the fit, as the inclusion of higher-order terms ($\Delta L > 2$) did not improve the fit quality or significantly affect the extracted $\Delta L = 0$ component. 

\begin{figure}[htb]
\hspace*{0.0cm}
\includegraphics[width=0.5\textwidth,clip]{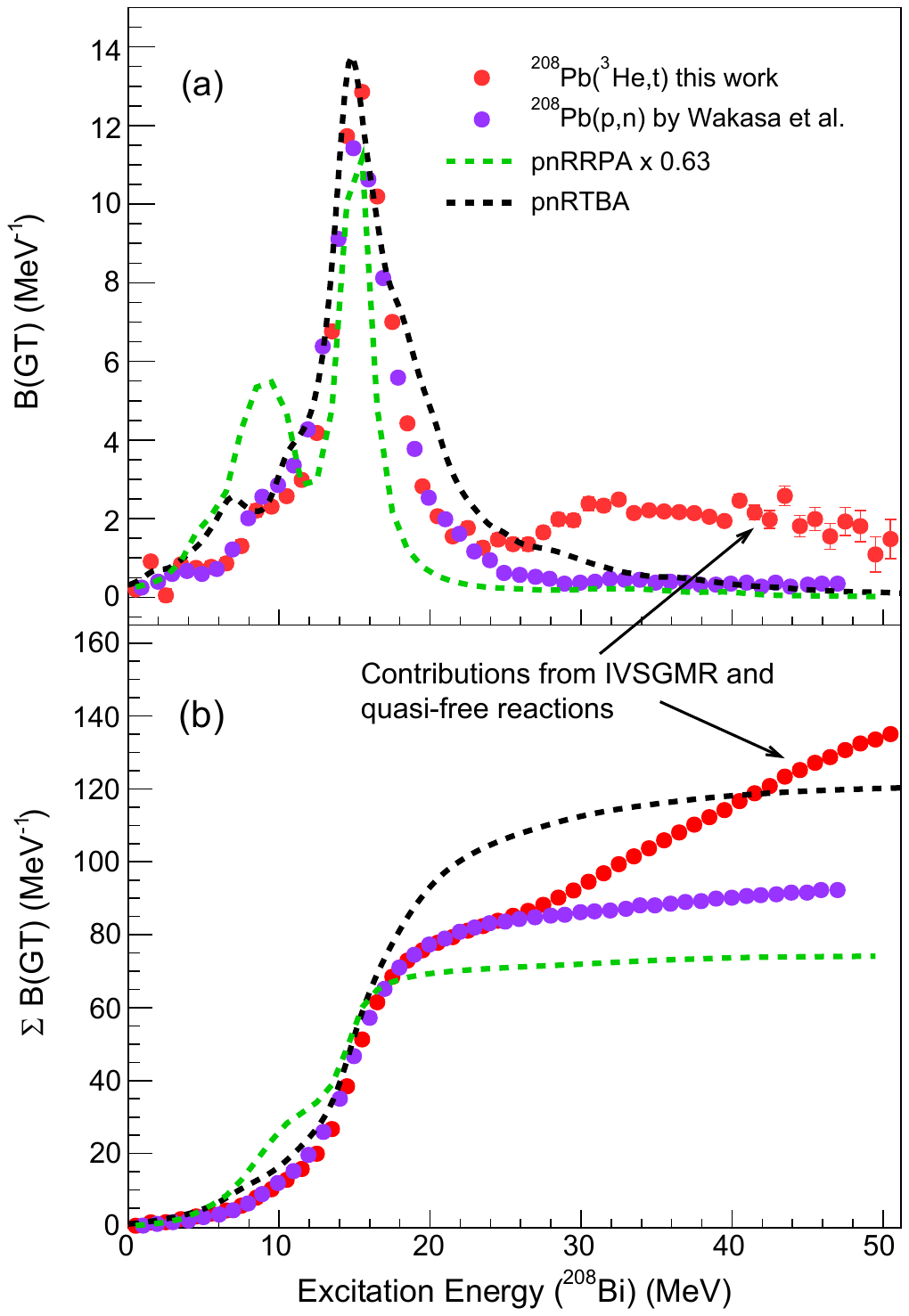}
\caption{(a) MDA-extracted $B$(GT) distribution per 1 MeV from the $^{208}$Pb($^{3}$He,t) experimental data (red dots). The error bars on the data represent
the statistical uncertainties. The $B$(GT) distribution per 1 MeV from the $^{208}$Pb(p,n) experiment in Ref. \cite{Wakasa2012} is also shown (purple dots). The dashed lines represent theoretical calculations from the proton–neutron relativistic time blocking approximation (pnRTBA), and the proton-neutron relativistic random phase approximation (pnRRPA), as described in the text. (b) Cumulative sums of the $B$(GT) distributions from both the $^{208}$Pb($^{3}$He,t) and $^{208}$Pb(p,n) experiments, together with the theoretical calculations from pnRTBA, and pnRRPA, as functions of excitation energy.}
\label{fig:BGT}
\end{figure}

The theoretical cross sections were calculated using the distorted wave Born approximation (DWBA) with the double-folding code FOLD/DWHI \cite{PETROVICH1977,J.Cook1984}. The effective nucleon-nucleon interaction of Love and Franey at 140 MeV \cite{LoveFraney1985} was double-folded over the one-body transition densities (OBTDs) of the projectile-ejectile and target-residue systems to construct the form factors. The OBTDs were obtained using normal-mode calculations \cite{HOFSTEE1995}, and the single-particle wave functions were determined using a Woods-Saxon potential. Optical model parameters (OMP) for the incoming channel were obtained from refitting elastic scattering data of Ref. \cite{YAMAGATA1995}. For the outgoing channel, the potential well depths were set to 85$\%$ of those in the incoming channel, while all other potential parameters remained unchanged following the procedure in Refs. \cite{VANDERWERF1989, Zegers2003}. 

Two examples of the angular distributions obtained from the MDA at excitation energies of 15.75 MeV and 22.75 MeV are shown in Fig. \ref{fig:MDA}(a) and Fig. \ref{fig:MDA}(b), respectively. The GT resonance peaks near 15.75 MeV, and the MDA in Fig. \ref{fig:MDA}(a) clearly shows a dominant monopole contribution to the excitation-energy spectrum. The isovector spin dipole resonance, and the much more weakly excited isovector giant dipole resonance, peak near 22.75 MeV, and a strong dipole contribution is visible in the MDA shown in Fig. \ref{fig:MDA}(b).  The results for all excitation-energy bins are included in the excitation energy spectra in panels (c)-(h) in Fig. \ref{fig:double_differential}. In addition to these results, for excitation energies below 8 MeV, an MDA was carried out with narrower binning to isolate individual GT transitions to low-lying excited states.  

\begin{figure}[htb]
\hspace*{0.0cm}
\includegraphics[width=0.5\textwidth,clip]{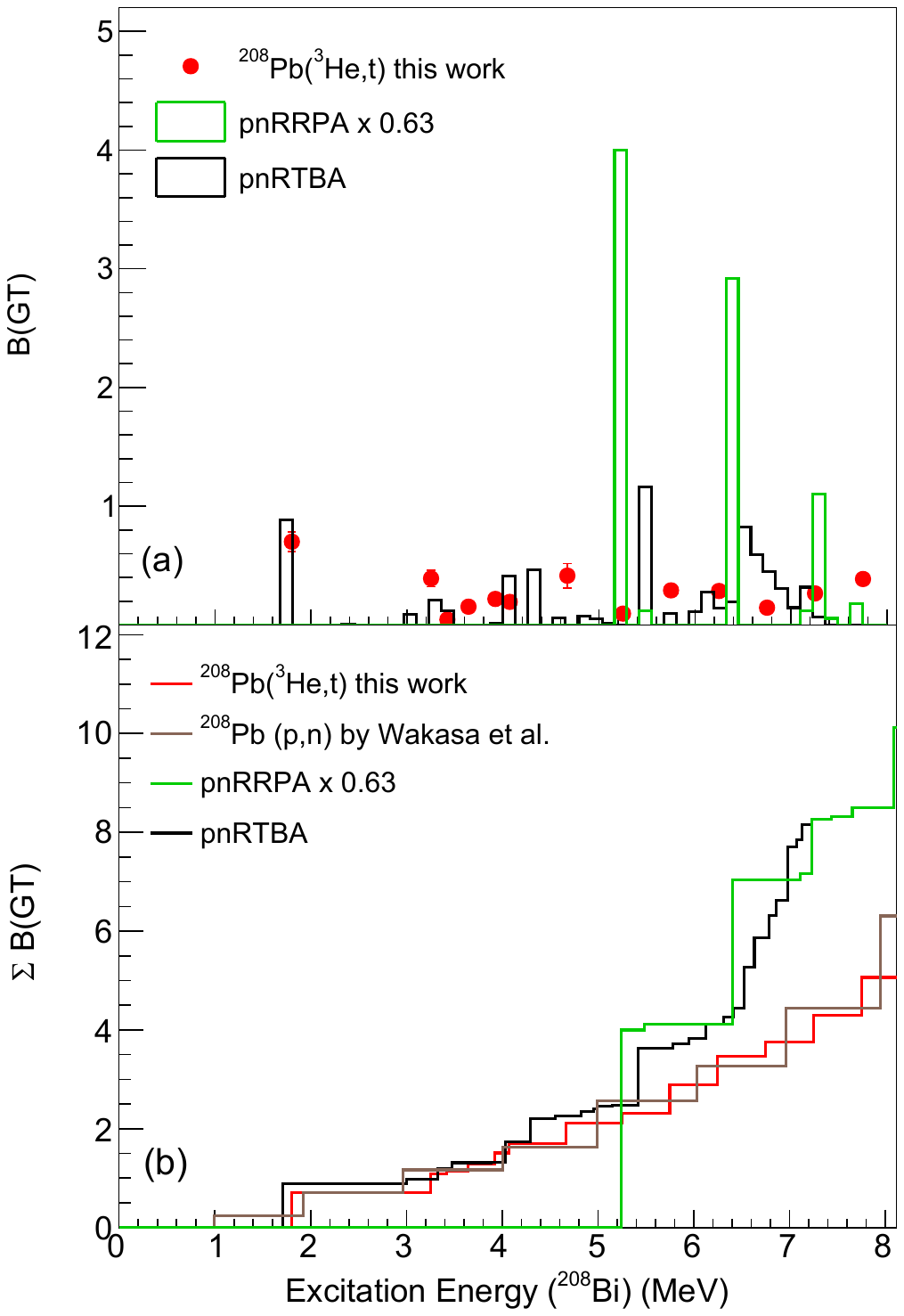}
\caption{(a) MDA-extracted low-lying $B$(GT) distribution from the $^{208}$Pb($^{3}$He,t) experimental data is shown as red dots. The error bars represent statistical uncertainties. The histograms show the corresponding theoretical calculations from the proton–neutron relativistic time blocking approximation (pnRTBA) and the proton-neutron relativistic random phase approximation (pnRRPA), as described in the text. (b) Cumulative sum of the $B$(GT) distribution from the present work (red solid line) is compared with previous experimental results from Refs.~\cite{Wakasa2012}, shown in brown. Theoretical results from pnRTBA and pnRRPA calculations are also shown as black and green lines, respectively.}
\label{fig:BGT_low_lyings}
\end{figure}

GT transitions are not the only monopole excitations that contribute to the excitation energy spectrum. The IAS is located at $E_{x} = 15.17$ MeV, and the broad isovector spin giant monopole resonance (IVSGMR), and its more weakly excited non-spin-transfer partner, the isovector giant monopole resonance (IVGMR), reside at $E_x \approx 35$ MeV \cite{PhysRevLett.84.3779,Zegers2003}.  The IAS is a sharp peak on top of the GT resonance and is easily identified and separated. The IVSGMR and IVGMR contribute at excitation energies above 25 MeV. The relative contributions of GT excitations and these giant resonances were studied in Ref. \cite{Wakasa2012} but are complicated by interferences between the GT and IVSGMR excitations \cite{PhysRevC.62.024319,PhysRevC.85.054313}. At these high excitation energies, contributions from quasifree reactions, due to interactions with a single target nucleon in which the rest of the target is a spectator, also become significant \cite{Erell1986,PhysRevC.48.2828,BERGQVIST1987,Prout1995,PhysRevC.51.526}. As these contributions tend to peak weakly at $0^{\circ}$ (see e.g. Ref. \cite{Douma2020} for a recent discussion), they can mimic monopole contributions to the excitation-energy spectrum, further complicating the extraction of GT strength above 25 MeV. At these higher excitation energies, the GT strengths are relatively small, and the contributions from other multipolarities to the CC neutrino cross sections become significant. Therefore, we will ignore the contributions from high-lying GT strength in the analysis of the neutrino-nucleus cross sections, as discussed below.  

To obtain the GT strengths, the extracted $\Delta L = 0$ component of the differential cross sections at $\theta$ = 0$\degree$ and finite reaction $Q$ value was first extrapolated to zero linear momentum transfer ($q = 0$ fm$^{-1}$), using the DWBA calculations discussed above:
\begin{eqnarray}
\begin{split}
\left(\frac{d\sigma}{d\Omega}\right)_{q=0} = \left[ \frac{\frac{d\sigma}{d\Omega}(Q = 0,\theta = 0\degree)}{\frac{d\sigma}{d\Omega}(Q = Q,\theta = 0\degree)}\right]_{\mathrm{DWBA}}\\
\times\left[\frac{d\sigma}{d\Omega}(Q = Q,\theta = 0\degree)\right]_{\mathrm{exp}}^{\Delta \mathrm{L=0}}.
\label{eq:extra}
\end{split}
\end{eqnarray}
Here, the subscripts “DWBA” and “exp” denote the calculated and experimental values, respectively.

The GT strengths were then calculated using Eq. \ref{eq:two}. The unit cross section $\hat{\sigma}_{GT}$ can be calibrated using transitions with known $B$(GT) values from $\beta$-decay data. In the present work, no such transitions are available, since the ground state of $^{208}$Bi has spin-parity $5^{+}$, making the transition between the ground states of $^{208}$Bi and $^{208}$Pb forbidden. Alternatively, $\hat{\sigma}_{GT}$ can be obtained from its phenomenologically established dependence on mass number \cite{Zegers2007}, resulting in $\hat{\sigma}_{GT} = 3.39$ mb/sr. However, the phenomenological dependence of $\hat{\sigma}_{GT}$ was only established up to mass number $A=120$. In Ref. \cite{Perdikakis2011}, the distortion factor $N$ and the volume integral $J_{\sigma\tau}$ were fitted as a function of mass number (also up to $A=120$), which can also be used to estimate $\hat{\sigma}_{GT}$ by using:
\begin{eqnarray}
\hat{\sigma}_{GT}=KNJ^2_{\sigma\tau},
\label{eq:tad}
\end{eqnarray}
where $K$ is a kinematic factor \cite{TADDEUCCI1987,Perdikakis2011}. This results in $\hat{\sigma}_{GT} = 1.78$ mb/sr for $^{208}$Pb. Unfortunately, the theoretical calculations for the ($^{3}$He,$t$) reaction are not sufficiently accurate to assist with the extrapolation from $A=120$ to $A=208$, resulting in a large systematic uncertainty.  Therefore, $\hat{\sigma}_{GT}$ was obtained by normalizing our data to experimental $B$(GT) values from the $^{208}$Pb($p$,$n$) reaction in Ref. \cite{Wakasa2012}. In that work, a phenomenological extrapolation of the unit cross section for the ($p$,$n$) reaction was also used, but the theoretical cross section calculations for the nucleonic probe are more accurate than for the composite ($^{3}$He,$t$) probe and support the extrapolated value for $^{208}$Pb with an uncertainty of 15\%.  

To normalize the extracted $B$(GT) values from the ($^{3}$He,$t$) data to the values extracted from the ($p$,$n$) data, the former were smeared with the $^{208}$Pb($p$,$n$) experimental energy resolution of 2.0 MeV (FWHM) prior to normalization. The extracted  $\hat{\sigma}_{GT}$ for the $^{208}$Pb($^{3}$He,$t$) reaction is 2.34 mb/sr, which is in between the values from the two extrapolations discussed above. In the remaining analysis and in the neutrino cross section calculations, the scaled GT values from the $^{208}$Pb($^{3}$He,$t$) reaction were used without smearing.      

The resulting $B$(GT) distribution and the cumulative sums as a function of excitation energy are shown in Fig. \ref{fig:BGT}(a) and Fig. \ref{fig:BGT}(b), respectively. The error bars on each data point refer to the statistical uncertainties. Both Fig. \ref{fig:BGT}(a) and Fig. \ref{fig:BGT}(b) also include the $^{208}$Pb($p$,$n$) experimental data from Ref. \cite{Wakasa2012}. The GT resonance at about 15 MeV is slightly narrower and peaks at a higher $B$(GT) in the new results compared to Ref. \cite{Wakasa2012} due to the better resolution of the ($^{3}$He,$t$) experiment. Above 25 MeV, the contributions from the IVSGMR and quasi-free reactions are visible in the new results. As discussed above, these data are not used in the neutrino-nucleus cross section calculations. Instead, the Lorentzian line shape of the GT resonance was extrapolated to higher excitation energies, resembling the results from Ref. \cite{Wakasa2012}.

To obtain the low-lying $B$(GT) values, a differential cross-section spectrum with a finely binned width of 0.1 MeV, shown in Fig.~\ref{fig:double_differential}(b), was used. Up to an excitation energy of 5 MeV, an MDA was performed for individual peaks observed in the experiment. Between 5 and 8 MeV, the MDA was performed per 0.5 MeV-wide bin in excitation energy, as individual peaks could not be separated. The procedure for calculating $B$(GT) was otherwise identical to the description above. The results are shown in Figs.~\ref{fig:BGT_low_lyings}(a) and \ref{fig:BGT_low_lyings}(b), and compared with the results from Ref. \cite{Wakasa2012}. The results are consistent, but the analysis based on the ($^{3}$He,$t$) data contains more detailed information about the strength distribution.

\section{Comparison between experimental and theoretical GT distributions}
In Fig. \ref{fig:BGT}, the experimental data are compared with the theoretical calculations using the pnRRPA and pnRTBA calculations discussed in Section \ref{sec:theory}. To account for GT quenching, the pnRRPA transition strengths shown in Fig. 3 were scaled by a factor of 0.63, consistent with the effective axial coupling $g_{A}$ = 1.0 employed in the neutrino cross section calculations discussed below. No quenching factor was applied to the pnRTBA transition strengths. Because the pnRRPA provides discrete excitation spectra, the B(GT) distribution is folded with a Lorentzian function of width $\Gamma=2.0$ MeV to facilitate comparison with the experimental data. Since the pnRTBA calculations contain mechanisms that distribute the strength, a folding with a Lorentzian function of width $\Gamma=1.0$ MeV was used. 

Both calculations have the main GT resonance at the correct excitation energy of about 15 MeV. GT strengths below the main resonances are due to core-polarization and back spin-flip excitations \cite{PhysRevC.48.2828, PhysRevC.51.526}.
The pnRRPA calculation displays a pronounced secondary peak at about 9 MeV and the pnRTBA calculations have a less pronounced peak at about 7 MeV. In the experimental data, a weaker shoulder in the strength distribution is observed at about 8 MeV. The total strength in the pnRRPA calculations is about 15\% below the experimental result, just within the experimental uncertainty. The pnRTBA calculations yield a total strength that is about 30\% higher than the experimental result up to an excitation energy of 25 MeV. 

At excitation energies below 8 MeV, as shown in Fig. \ref{fig:BGT_low_lyings}, the pnRTBA calculations do well in describing the low-lying GT strength, correctly predicting the transition to the first $1^{+}$ state at 1.8 MeV. Between 2 and 5 MeV there are differences between the pnRTBA calculations and the experimental results, but the general structure of the experimental strength distribution is well reproduced. Between 5 and 8 MeV, the pnRTBA calculations predict significantly more strength than extracted from the data. In the pnRRPA calculations, the first GT transition is to a state at about 5.2 MeV, and the strength between 5 and 8 MeV is also significantly higher than extracted from the data.    

\section{CC neutrino cross sections}
In this section, the CC neutrino-nucleus cross section calculations are presented following the description of Section \ref{sec:theory}.C. Note that the cross sections are displayed as a function of neutrino energy in binned histograms. The calculation of the cross section in each bin was performed for the central neutrino-energy value of that bin.

\subsection{Zero-momentum-transfer approximation}
\begin{figure}[htb]
\hspace*{0.0cm}
\includegraphics[width=0.5\textwidth,clip]{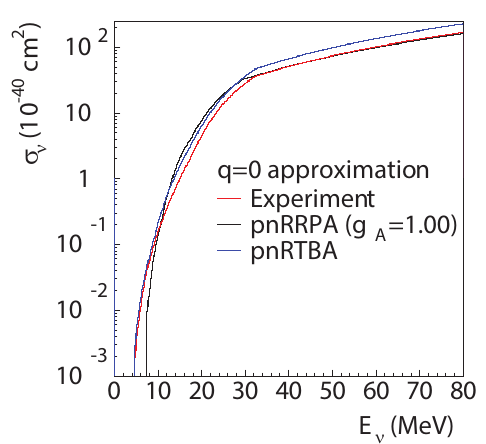}
\caption{Comparison of the CC neutrino-$^{208}$Pb cross sections as a function of the electron-neutrino energy in the zero-momentum approximation by using the experimentally obtained GT strength distribution (red), and the theoretical strength distributions based on the pnRRPA (black) and pnRTBA (blue).}
\label{fig:comp}
\end{figure}

In Fig. \ref{fig:comp}, the zero-momentum-transfer ($q=0$) approximation is used to compare the cross sections including the contribution from the Gamow-Teller transitions only. As discussed below, by using the $q=0$ approximation, the cross sections due to GT contributions are overestimated at higher neutrino energies, but this approximation is nevertheless sometimes used for calculating CC neutrino cross sections and it is helpful to understand the discrepancy with calculations that do not apply this approximation. 

For relatively low neutrino energies ($E_{\nu}$), details of the GT strength distribution are important for obtaining accurate cross sections. Note that the threshold for CC neutrino-induced reaction on $^{208}$Pb is 2.8 MeV and the first observed $1^{+}$ state is at 1.8 MeV. Therefore, the cross section is zero below $E_{\nu}=4.6$ MeV. Since the pnRTBA calculations do well in reproducing the low-lying strength distribution based on the experimental data, the corresponding neutrino cross sections do well in reproducing those based on the experimental results, up to a neutrino energy of about 10 MeV.  Since the pnRRPA calculations do not reproduce the low-lying strength distribution well, the neutrino cross sections below 10 MeV are underestimated. With increasing neutrino energy, the situation is reversed as the details of the GT strength distribution matter less and, ultimately, the total GT strength is most important for estimating the total CC neutrino cross section. Since the pnRRPA calculation reproduces the total strength observed in the experimental data  better than the pnRTBA calculation, the neutrino-induced cross section based on the former provides a better estimate for neutrino energies above 30 MeV.    

\subsection{Finite-momentum transfer calculations including states with $J^{\pi}= 0^{\pm}-4^{\pm}$}
\begin{figure}[htb]
\hspace*{0.0cm}
\includegraphics[width=0.5\textwidth,clip]{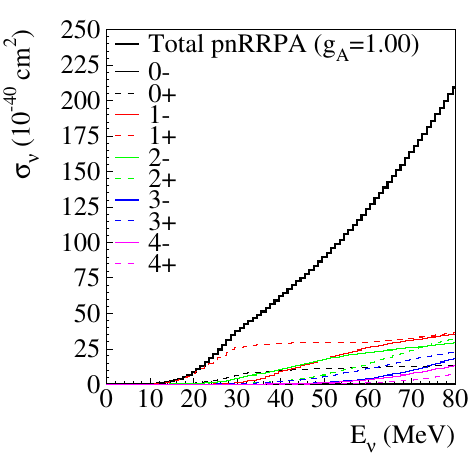}
\caption{Contributions from transitions to final states with different spin-parities to the total CC neutrino-$^{208}$Pb cross sections as a function of electron-neutrino energy by using the pnRRPA.}
\label{fig:mult}
\end{figure}

With increasing neutrino energy, the $q=0$ approximation becomes increasingly invalid. In addition, transitions to final states with different spins contribute, including to final states with positive and negative parity. $g_A$=1 is used consistently in all multipoles. In Fig. \ref{fig:mult}, the total CC neutrino cross section, calculated with pnRRPA, is plotted as a function of neutrino energy, taking into account the finite-momentum transfers and the contributions of transitions to final states with different spins and parities. In general, transitions associated with increasing angular momentum transfers contribute at higher neutrino energies, as the corresponding strength distributions peak at higher excitation energies and the increased angular momentum transfer is better matched with increased linear momentum transfer.

\begin{figure}[htb]
\hspace*{0.0cm}
\includegraphics[width=0.5\textwidth,clip]{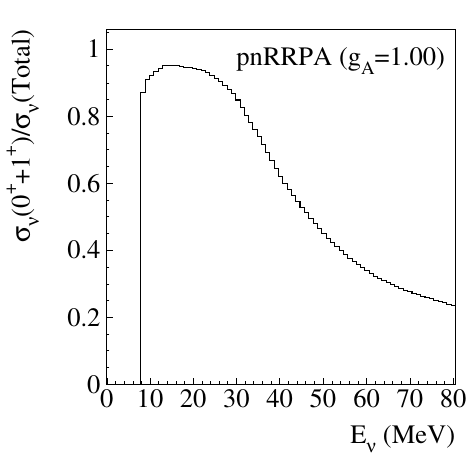}
\caption{Relative contributions from transitions to $0^{+}$ (primarily Fermi) and $1^{+}$ (primarily Gamow-Teller) to the total CC neutrino-$^{208}$Pb cross section as a function of electron-neutrino energy in pnRRPA.}
\label{fig:frac}
\end{figure}

As strength distributions based on experimental data are available for GT and Fermi transitions, it is helpful to understand what fraction of the total neutrino cross section is due to the contributions from the transitions to the $0^{+}$ and $1^{+}$ final states. This is shown in Fig. \ref{fig:frac}, in which the ratio of the neutrino cross section due to the transitions to the $0^{+}$ and $1^{+}$ final states to the total neutrino cross section is shown. Up to a neutrino energy of 30 MeV, this ratio exceeds 0.85. Note that in the pnRRPA calculations, the first $1^{+}$ state appears at an excitation energy of about 5.2 MeV, so that the neutrino cross section below 8 MeV is zero if only transitions to $0^{+}$ and $1^{+}$ states are considered.  
The contribution from the transition to the $0^{+}$ IAS starts at $E_{\nu}=18$ MeV. For $E_{\nu}\gtrsim 30$ MeV, the contributions from transitions to final states with higher multipolarity and/or negative parity increase and become dominant above $E_{\nu}=45$ MeV. 

\subsection{Uncertainties due to quenching}
\begin{figure}[htb]
\hspace*{0.0cm}
\includegraphics[width=0.45\textwidth,clip]{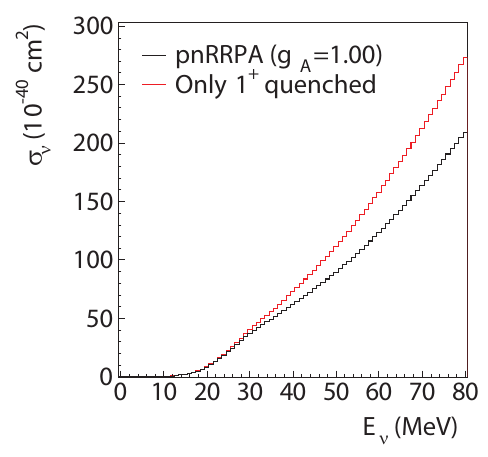}
\caption{(top) Total CC neutrino cross section as a function of electron-neutrino energy in pnRRPA under the assumption that only transitions to $1^{+}$ final states are quenched ($g_{A}=1.0$), shown in red, and under the assumption that $g_{A}=1.0$ for all multipole transitions, shown in black.}
\label{fig:quench}
\end{figure}

A systematic uncertainty is present in the theoretical calculations due to the limited information about the quenching of the weak axial coupling constant $g_{A}$. Experimentally, it is known that GT transitions to the $1^{+}$ states are quenched and that the Fermi transition strength to the $0^{+}$ IAS is not quenched. However, information about the quenching of transitions to states with other multipolarities is limited. As a simple estimate of the uncertainty, two calculations for the neutrino cross section were performed as shown in Fig. \ref{fig:quench}. The black curve indicates the base calculations in which $g_{A}=1.0$ for all multipole transitions. For the calculations indicated by the red curve, it was assumed that only transitions to $1^{+}$ were quenched. Up to neutrino energies of about 30 MeV, the differences between the two calculations are small, as the contributions from transitions other than GT and Fermi are small. The difference grows to about 30\% at $E_{\nu}=80$ MeV. It could also be that transitions to other multipolarities are quenched more strongly than GT transitions. That would lead to a reduced neutrino cross section.   

\subsection{Best estimate for the CC neutrino cross section}
\begin{figure}[htb]
\hspace*{0.0cm}
\includegraphics[width=0.45\textwidth,clip]{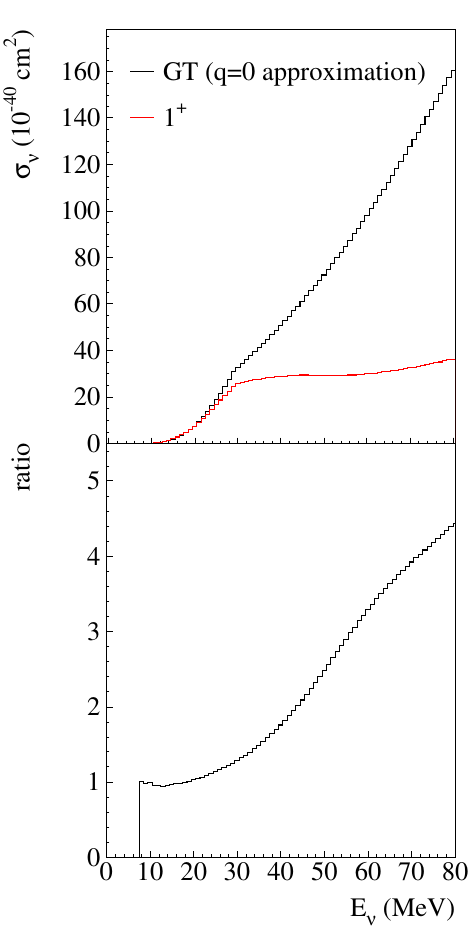}
\caption{(top) Comparison of the electron-neutrino-$^{208}$Pb cross section as a function of electron-neutrino energy in pnRRPA for transitions to $1^{+}$ final states. The black curve corresponds to using the GT contributions only in the zero-momentum approximation. The red curve corresponds to a full calculation at finite momentum. (bottom) The ratio between the two curves in the top panel, indicating the factor by which the estimated neutrino cross section is overestimated if the GT strength distribution is used in the zero-momentum approximation.}
\label{fig:approx}
\end{figure}

To achieve the best estimate for the neutrino-$^{208}$Pb cross sections, it is beneficial to combine what is known experimentally about Fermi and GT transitions with the theoretical calculations that include all transitions. While the theoretical calculation for the Fermi transition to the IAS already matches the experimental data, this is not the case for the GT transitions. To include information from the experimental GT strength distribution, the following procedure was used. As a first step, the neutrino cross section calculations in pnRRPA in the $q=0$ approximation were compared with the full calculation for transitions to $1^{+}$ final states, as shown in Fig. \ref{fig:approx}. For low neutrino energies the two cross sections are close, but for $E_{\nu}\gtrsim 30$ MeV, the calculated cross sections in the $q=0$ approximation are much higher, primarily because with increasing neutrino energy, the momentum transfer increases, creating a strong momentum mismatch for transitions with $\Delta L=0$. In the bottom panel of Fig. \ref{fig:approx}, the ratio between the two calculations is shown. This ratio was then used to make a modified estimate for the neutrino cross sections to $1^{+}$ states by using the experimental GT strength distribution:
\begin{multline}
\sigma_{\nu}^{\rm mod}(E_{\nu},1^{+})=\sigma_{\nu}^{\rm exp}(E_{\nu},\textrm{GT}, q=0) \times \\\frac{\sigma_{\nu}^{\rm pnRRPA}(E_{\nu},1^{+})}{\sigma_{\nu}^{\rm pnRRPA}(E_{\nu},\textrm{GT}, q=0)}.
\label{eq:estimate}
\end{multline}
Here, $\sigma_{\nu}^{\rm exp}(E_{\nu},\text{GT}, q=0)$ are the neutrino cross sections calculated in the $q=0$ approximation based on the experimental strength distribution, and the ratio in the second line is the inverse of the curve plotted in the bottom panel of Fig. \ref{fig:approx}.  

\begin{figure}[htb]
\includegraphics[width=0.45\textwidth,clip]{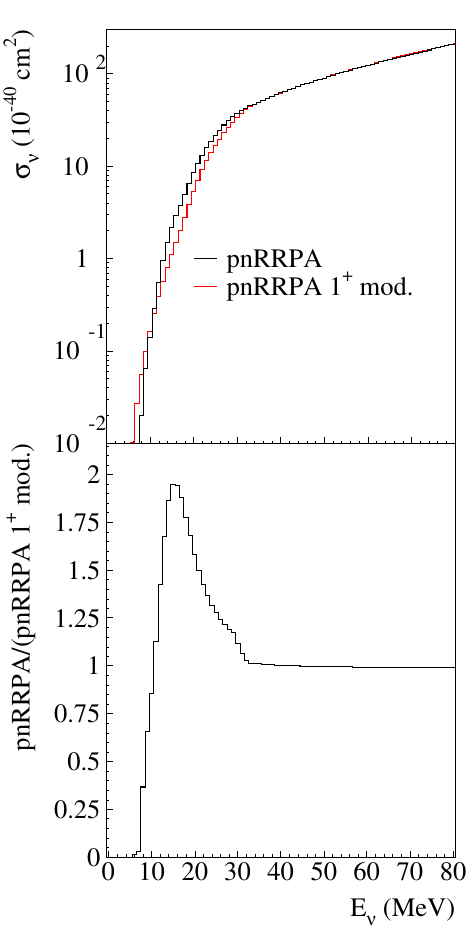}
\caption{ (top) Comparison of the CC neutrino-$^{208}$Pb cross section as a function of electron-neutrino energy in the pnRRPA calculation including all multipoles, and one in which the contribution from transitions to $1^{+}$ states is replaced by a contribution based on the experimental GT strength distribution after correcting for the overestimate due to the zero-momentum approximation based on the curve in the bottom panel of Fig. \ref{fig:approx}. (bottom) The ratio of the two cross sections in the top panel.  }
\label{fig:quench2}
\end{figure}

Fig. \ref{fig:quench2} shows the comparison between the neutrino cross sections calculated using the pnRRPA framework including all multipoles (black) and the modified version in which the contribution from transitions to $1^{+}$ states based on the pnRRPA framework were replaced by estimated contribution based on Eq. (\ref{eq:estimate}) that includes information from the experimental GT strength distribution. The top panel shows the cross sections and the bottom panel the ratio between these two calculations. In the neutrino energy region up to about 30 MeV, the differences between the two calculations are significant, since the neutrino cross sections are sensitive to the details of the GT strength distribution, and the pnRRPA GT distribution deviates significantly from the experimental distribution. Close to threshold, the neutrino cross section calculated after including the experimental results is higher than the pure pnRRPA calculation, and for $E_{\nu}\gtrsim 12$ MeV the situation is reversed. For $E_{\nu}\gtrsim 30$ MeV, the two cross sections are near identical.    

\subsection{Comparison with measured CC neutrino cross sections on Pb}
The CC neutrino cross sections on natural Pb (which has 52.4\% $^{208}$Pb) have been studied using neutrinos produced at the Spallation Neutron Source (SNS) at Oak Ridge National Laboratory by the COHERENT collaboration \cite{PhysRevD.108.072001}. The neutrino energy distribution ranged from 0 to just over 50 MeV, with a peak energy of about 35~MeV \cite{Akimov2017}. The measurement was performed by detecting neutrons emitted from the deexcitation of Bi following the excitation of Pb through the CC neutrino reaction. The differences between the CC neutrino cross sections on the Pb isotopes in natural Pb were assumed to scale with the difference between the number of neutrons and protons, $(N-Z)$, based on the Fermi and GT sum rule that scale with $(N-Z)$. The analysis of the neutron signal in Ref. \cite{PhysRevD.108.072001} is complex due to the presence of background. In comparison with the expected number of events estimated using the code MARLEY \cite{GARDINER2021108123,MARLEY} only $0.29^{+0.17}_{-0.16}$ times the expected number was found. This calculation used the GT strength distribution of Ref. \cite{Wakasa2012}, employed the $q=0$ approximation, and contributions from other transitions except the Fermi transition were ignored. The inclusive CC neutrino cross section on $^{208}$Pb based on the $q=0$ approximation was calculated using MARLEY as $(42.1\pm4.7) \times 10^{-40} \textrm{ cm}^{2}$, with the uncertainty due to the uncertainty in the GT strength from Ref. \cite{Wakasa2012} only. 

By using the neutrino energy distribution from Ref. \cite{Akimov2017}, CC neutrino cross sections on $^{208}$Pb were calculated based on the results in the previous section. By using the pnRRPA calculation with finite-momentum transfer that is modified to use the experimental GT strength distribution to estimate the contribution from transitions to $1^{+}$ states, a cross section of $(39.2\pm4.4(\textrm{exp.})\pm5.9(\textrm{theo.})) \times 10^{-40} \textrm{ cm}^{2}$ is found, with the first uncertainty being due to the uncertainty in the experimental GT strengths and the second due to the uncertainty in the treatment of quenching in $g_A$ used in the theoretical calculations. The contribution from transitions to $0^{+}$ and $1^{+}$ states is $24.1\times 10^{-40} \textrm{ cm}^{2}$, 61\% of the total cross section. The contribution to the total cross section due to transitions to states with other spins and parities is 39\%. The reduction in cross section due to performing the calculation at finite momentum is balanced by the inclusion of these other transitions. Hence, the improved estimates of the neutrino cross sections do not explain that only a fraction of the expected events was observed in the experiment by the COHERENT collaboration. In addition, the inclusion of transitions to states of higher spins and with negative parities leads to enhanced contributions from excitations of $^{208}$Bi at higher excitation energies and an increase in the number of neutrons emitted, which should increase the number of events observed in the experiment. On the other hand, in the estimates of Ref. \cite{PhysRevD.108.072001} it was assumed that the decay of $^{208}$Bi was statistical in nature only and proceeded through the emission of neutrons and photons. This is not completely correct, as it is known that direct decay by proton emission occurs. For example, for the Gamow-Teller resonance the direct decay by proton emission amounts to $(4.9\pm1.3$)\% \cite{AKIMUNE1994107}, for the isovector spin-dipole resonance it is $(13.4\pm3.9)$\% \cite{PhysRevC.61.011304}, and for the IVSGMR it is as high as $(52\pm12)$\% \cite{Zegers2003}. The higher the excitation energy, the lower the hindrance of direct decay by proton emission due to the Coulomb barrier. In addition, the decay by neutron emission from the $0^{+}$ IAS is special because it is forbidden by isospin selection rules. Although decay by neutron emission is still possible since isospin is not a good quantum number, this branch is only $(39\pm3)$\%  \cite{BORDEWIJK1994453}. So, there are mechanisms that increase and decrease the number of neutrons emitted compared to assumptions made in Ref. \cite{PhysRevD.108.072001}, and they will partially compensate.             

\section{\label{sec:level5}Summary and Outlook}
The CC neutrino-induced reaction cross sections on $^{208}$Pb were studied through a combination of experimental and theoretical techniques. Theoretical calculations for the GT transition strengths were performed in pnRTBA and pnRRPA frameworks and tested against experimental data obtained from the $^{208}$Pb($^{3}$He,$t$) charge-exchange reaction. For the purpose of the normalization of the GT strengths, results from the $^{208}$Pb($p,n$) reaction of Ref. \cite{Wakasa2012} were utilized. The pnRTBA calculations do well in describing the strength distribution at low excitation energies, but predict more strength than observed above 16 MeV, leading to an overall excess of GT strength of 30\%. Calculations in pnRRPA with $g_{A}$ set to 1.0 to account for quenching, result in transition strengths that are about 15\% too low, but just within the experimental uncertainties. The pnRRPA calculations with $g_{A}$ set to 1.0, and to a lesser degree the pnRTBA calculations, overestimate the GT strength around 8 MeV. 

The pnRRPA calculations were used to calculate transitions to final states with other spins and parities, necessary for calculating the CC neutrino cross sections up to higher neutrino energies. It was found that for neutrino energies in excess of about 30 MeV, these additional contributions become very significant and dominant at about 45 MeV. Uncertainties in the nature of quenching of transition strength become significant for neutrino energies above 30 MeV, rising to about 30\% at 80 MeV. Theoretical calculations of the neutrino cross sections in the zero-momentum transfer approximation for GT transitions were compared with calculations without that approximation for transitions to $1^{+}$ final states. For neutrino energies above 30 MeV, the approximation leads to a strong overestimation of the  CC neutrino cross section. The comparison between the two calculations is used to estimate the neutrino cross section to $1^{+}$ final states based on the GT strength distribution extracted from the experimental data. By combining this estimate with the contributions from transitions to other final states based on the pnRRPA calculations, the best overall estimate for the CC neutrino cross sections is obtained.

This best estimate is used to calculate the expected cross section for an experiment performed by the COHERENT collaboration that employed neutrinos with energies ranging from 0 to about 50 MeV \cite{PhysRevD.108.072001}. In that experiment, the obtained cross section was $0.29^{+0.17}_{-0.16}$ times smaller than expected   based on a calculation utilizing the zero-momentum approximation and only included GT and Fermi transitions. In this work, it was found that while performing the calculation without that approximation reduced the cross section due to the GT and Fermi transitions by about 40\%, the contribution from transitions to states with other spins and parities compensated for this reduction, resulting in an estimated cross section that is similar to the earlier estimate. Therefore, in spite of achieving a more complete and reliable estimate for the CC neutrino cross section, the discrepancy between the measured CC neutrino-$^{208}$Pb cross section and its theoretical prediction cannot be understood based on the outcome of this work. 

The method developed for combining GT and Fermi strengths obtained from experiment with theoretical calculations for transitions with other multipolarities will be useful for estimating other CC neutrino cross sections.

\section{\label{sec:level7}Acknowledgements}
N.P. and R.S. acknowledge support by the Croatian Science Foundation under the project Relativistic Nuclear Many-Body Theory in the Multimessenger Observation Era (HRZZ-IP-2022-10-7773). The work of N.D.P. and R.Z. was supported by the US National Science Foundation under grant numbers PHY-2514797 and PHY-2609824. The work of E.L. was supported by the US National Science Foundation under grant number PHY-2515056. The $^{208}$Pb($^{3}$He,$t$) data used in this work were originally published in Ref. \cite{Zegers2003} and R.Z. sends his appreciation to the co-authors of the original paper. A.R. acknowledges support by the U.S. Department of Energy under Award No. DE-NA0004245 (NNSA, the Stewardship Science Academic Alliances program).

\bibliography{biblio}
\end{document}